\documentclass[%
reprint,
superscriptaddress,
amsmath,amssymb,
aps,
pra,
floatfix,
]{revtex4-2}
\usepackage{graphicx}% Include figure files
\usepackage{dcolumn}% Align table columns on decimal point
\usepackage{bm}% bold math
\usepackage{orcidlink}
\usepackage{bbm}
\begin{document}
%
% \preprint{APS/123-QED}
%
\title{Deep Generative Optimization for Quantum Control}
\author{Shunsuke Daimon
\orcidlink{0000-0001-6942-4571}
}
\email{daimon.shunsuke@qst.go.jp}
\affiliation{
Quantum Materials and Applications Research Center,
National Institutes for Quantum Science and Technology, Takasaki, Gunma 370-1292, Japan
}
\affiliation{
School of Engineering, Institute of Science Tokyo, 2-12-1 Ookayama, Meguro, Tokyo 152-8552, Japan
}
\author{Genko Genov
\orcidlink{0000-0002-4538-6686}
}
\affiliation{Institute for Quantum Optics and Center for Integrated Quantum Science and 
Technology, Universit\"{a}t Ulm, D-89081 Ulm, Germany}
\author{Ressa S. Said
\orcidlink{0000-0003-4510-6397}
}
\affiliation{Institute for Quantum Optics and Center for Integrated Quantum Science and 
Technology, Universit\"{a}t Ulm, D-89081 Ulm, Germany}
\affiliation{XeedQ GmbH, Wilhelm-Runge-Stra\ss e 10/3, 89081 Ulm, Germany}
\author{Yu-ichiro Matsushita
\orcidlink{0000-0002-9254-5918}
}
\affiliation{
Quantum Materials and Applications Research Center,
National Institutes for Quantum Science and Technology, Takasaki, Gunma 370-1292, Japan
}
\affiliation{
Quemix Inc.,
Taiyo Life Nihombashi Building,
2-11-2,
Nihombashi Chuo-ku, 
Tokyo 103-0027,
Japan
}
\affiliation{
Department of Physics,
The University of Tokyo,
Tokyo 113-0033,
Japan
}
\author{Fedor Jelezko
\orcidlink{0000-0001-5759-3917}
}
\affiliation{Institute for Quantum Optics and Center for Integrated Quantum Science and 
Technology, Universit\"{a}t Ulm, D-89081 Ulm, Germany}
\author{Takeshi Ohshima
\orcidlink{0000-0002-7850-3164}
}
\affiliation{
Quantum Materials and Applications Research Center,
National Institutes for Quantum Science and Technology, Takasaki, Gunma 370-1292, Japan
}
\affiliation{
Department of Materials Science, Tohoku University, Sendai, Miyagi 980-8579, Japan
}
\author{Takayuki Iwasaki
\orcidlink{0000-0001-6319-7718}
}
%
% \affiliation{
% Department of Electrical and Electronic Engineering, School of Engineering, Institute of Science Tokyo, 2-12-1 Ookayama, Meguro, Tokyo 152-8552, Japan
% }
\affiliation{
School of Engineering, Institute of Science Tokyo, 2-12-1 Ookayama, Meguro, Tokyo 152-8552, Japan
}

\date{\today}
\begin{abstract}
High-fidelity qubit control requires optimizing control pulses in a high-dimensional waveform space. Conventional methods, such as a gradient-free dressed chopped random basis (dCRAB) method, restrict waveforms to a linear combination of a limited set of basis functions, limiting expressivity and requiring many costly evaluations. We propose a deep generative optimization protocol using a variational autoencoder (VAE) that compresses 500-dimensional pulse waveforms into an 8-dimensional latent vector. The trained VAE decoder serves as an expressive waveform generator, enabling direct optimization in the low-dimensional latent space without relying on any predefined basis. Because the number of optimization variables is reduced, a direct-search optimizer can find high-fidelity pulses with fewer cost-function evaluations than conventional methods. Applied to a spin qubit under Ornstein--Uhlenbeck noise, our method reduces the average infidelity from $1.2\%$ (best dCRAB waveform) to $0.9\%$ at a noise correlation time of $100\,\mu\mathrm{s}$, a $25\%$ reduction. Consistent improvement is observed across correlation times from $100\,\mu\mathrm{s}$ to $0.01\,\mu\mathrm{s}$. Our approach is platform-agnostic and readily extensible to other qubit platforms, providing a scalable path to high-performance quantum control.
\end{abstract}
\maketitle
The ability to control a quantum system with high fidelity is the crucial foundation for quantum computation, communication, and sensing \cite{Nielsen2010, Riaz2019, Rembold2020, Koch2022}. Across every physical platform, such as solid-state spins, superconducting circuits, trapped ions, and neutral atoms, the optimal control problem reduces to shaping an electromagnetic waveform that drives the system from one quantum state to another with minimal error. In principle, the degrees of freedom in waveform design are infinite-dimensional, limited only by the bandwidth of the control hardware. Thus, it is necessary to search the high-dimensional space to obtain an optimal waveform that achieves the desired control while the quantum system is exposed to inevitable noise.\par
The current standard methods for waveform optimization are gradient-based approaches such as gradient ascent pulse engineering (GRAPE)~\cite{Khaneja2005} and gradient-free strategies such as chopped random basis (CRAB)~\cite{Doria2011,Caneva2011} and its refined version, dressed chopped random basis (dCRAB)~\cite{Rach2015,Muller2022}. These methods parameterize a control waveform as a linear combination of a modest set of basis functions such as sinusoids and rectangular windows, reducing the infinite-dimensional control problem to a finite-dimensional parameter optimization. While this parametrization makes the search space tractable, it also imposes a hard limit on the expressive power of pulses. Many physically useful waveforms lie outside the spanned subspace. Moreover, the optimization typically requires thousands of costly simulations or measurements of the system dynamics, which severely restricts scalability to a larger number of qubits or to real-time experimental feedback loops.\par
In parallel, deep generative models have emerged as powerful tools for learning compact latent representations of high-dimensional data \cite{Bengio2013, Kingma2014}. In particular, variational autoencoders (VAEs) provide an encoder-decoder pair that maps high-dimensional data onto a low-dimensional latent space while preserving the essential structure of the original dataset \cite{Kingma2014, Kingma2019}. Recently, these models have been increasingly used to learn compact representations of complex high-dimensional data arising in quantum technologies, for example, in quantum-state reconstruction \cite{Rocchetto2018}, the analysis of quantum-transport fingerprints \cite{Daimon2022}, and interpretable representation learning of quantum data \cite{Schoulepnikoff2025}. By construction, a VAE can encode pulse waveforms for quantum optimal control into a low-dimensional latent space and decode waveforms from the latent space without assuming a predefined basis. This fact indicates that the VAE decoder can serve as an expressive waveform generator with a low-dimensional parameter space.\par
In this work, we develop a VAE-accelerated pulse-optimization protocol for a noisy spin qubit. A convolutional VAE is trained on dCRAB-derived waveforms to compress a 500-dimensional pulse waveform into an 8-dimensional latent vector, and optimization is performed directly in this latent space. For a spin qubit under realistic Ornstein--Uhlenbeck (OU) noise, our method reduces the average infidelity from $1.2\,\%$ (best dCRAB-derived waveform) to $0.9\,\%$. For the trained model, the quantum fidelity varies smoothly across the latent space, which explains the success of latent-space optimization. The trained decoder remains effective across different noise conditions, for example correlation times from $100\,\mu\mathrm{s}$ to $0.01\,\mu\mathrm{s}$, without requiring retraining. Because the method requires only the ability to generate and evaluate pulse sequences, it is inherently platform-agnostic and can be extended to superconducting circuits, trapped ions, and neutral atoms.\par
%
%
%
%
% Methods
%
As the target system for pulse optimization, we consider a spin qubit controlled by a resonant pulse. In the rotating frame of the qubit, and within the rotating-wave approximation, the stochastic Hamiltonian in the presence of noise is written as
\begin{equation}
\hat{H}(t)=\frac{\delta(t)}{2}\,\hat{\sigma}_{z}
+\frac{\Omega}{2}\,f(t)\big[1+\epsilon(t)\big]
\big[\cos\phi(t)\,\hat{\sigma}_{x}+\sin\phi(t)\,\hat{\sigma}_{y}\big],
\label{eq:ham}
\end{equation}
where $\hat{\sigma}_{x,y,z}$ are the Pauli operators, $\Omega$ is the base Rabi frequency, $f(t)$ is the dimensionless pulse amplitude, and $\phi(t)$ is the pulse phase. The detuning noise $\delta(t)$ and the fractional amplitude error $\epsilon(t)$ are modeled as independent OU stochastic processes \cite{Uhlenbeck1930, Gillespie1996, Fahrurrachman2023, Lim2025},
\begin{equation}
X(t+ \Delta t)=X(t) e^{-\Delta t/\tau_X}+\sigma_X\sqrt{1-e^{-2\Delta t/\tau_X}} \xi(t),
\label{eq:ou_corr}
\end{equation}
where $\Delta t$ is the time step, $\tau_X$ is the noise correlation time, $\sigma_X$ is the standard deviation, $X(0)\sim\mathcal{N}(0,\sigma_X^2)$, $\xi(t)\sim\mathcal{N}(0,1)$, and $X\in\{\delta,\epsilon\}$. The detuning noise has a finite correlation time $\tau_\delta$, whereas the amplitude error is treated as quasi-static ($\tau_\epsilon\to\infty$) with a small standard deviation $\sigma_{\epsilon}$, which is consistent with typical experimental conditions \cite{Lim2025, Senkalla2024, Salhov2024, Grimm2025}. Although analytically designed pulses, such as rectangular or Gaussian waveforms, are sufficient for perfect qubit control in a noiseless model, noise substantially lowers the control fidelity. Consequently, these fixed waveforms are not sufficiently robust, motivating pulse-shape optimization.\par
The qubit state is time-evolved under $\hat{H}(t)$ by solving the Schr\"{o}dinger equation. For a target state $|\psi_{\mathrm{target}}\rangle$, the quantum fidelity of the final state $|\psi(T)\rangle$ is generally defined as
\begin{equation}
F=\left|\langle\psi_{\mathrm{target}}|\psi(T)\rangle\right|,
\label{eq:fid}
\end{equation}
where $T$ is the pulse duration.\par
To enable a direct comparison with previous optimal-control studies, we adopt the same calculation conditions as those used for the dCRAB reference results in Ref.~\cite{Lim2025}. In our implementation, the pulse duration is $T=500\,\mathrm{ns}$, the base Rabi frequency is $\Omega=2\pi\times1\,\mathrm{MHz}$, the pulse amplitude is constrained to $|f(t)|\le 5$, and the phase is fixed to $\phi(t)=\pi/2$. We use detuning noise correlation times $\tau_\delta \in \{100, 10, 1, 0.1, 0.01\}\,\mu\mathrm{s}$, and the amplitude error standard deviation is $\sigma_{\epsilon}=0.05$ \cite{Lim2025}. We consider population inversion from $|0\rangle$ to $|1\rangle$. The detailed numerical values of the physical and noise parameters are provided in Secs. S1 and S2 of the Supplemental Material \cite{SM}.\par
%
%
%
%
%
%
%
% Results and Discussions
%
\begin{figure}[t]
\begin{center}
\includegraphics[width=84mm]{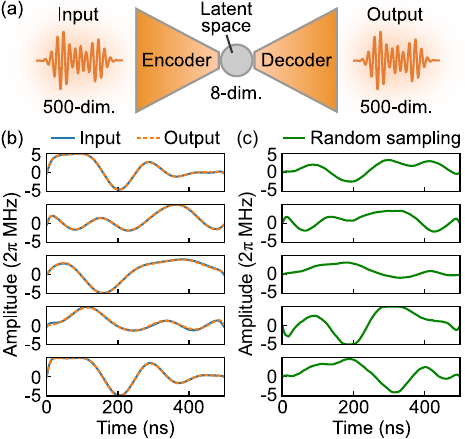}
\end{center}
\caption{(a) A schematic illustration of the encoding and decoding process of a pulse waveform using a variational autoencoder (VAE). (b) Examples of input waveforms from the test data (blue solid lines) and their corresponding outputs generated using a trained VAE (orange dashed lines). (c) Waveforms generated from latent variables randomly sampled from the latent space of a trained VAE (green solid lines).
}
\label{fig1}
\end{figure}
We next describe the VAE used to generate control-pulse waveforms from a low-dimensional latent space. Figure \ref{fig1}(a) shows a schematic illustration of the VAE model used in this study (see Sec. S4 of the Supplemental Material \cite{SM} for more detailed structure). The encoder takes a 500-dimensional waveform as input and compresses it into an 8-dimensional latent vector. The decoder then takes this latent vector as input and reconstructs a 500-dimensional waveform. With experimental applications in mind, the decoder output is post-processed by a moving-average low-pass filter and by a scaling function. The post-processing removes high-frequency components from the output and yields smooth and experimentally realizable waveforms. The encoder and decoder are trained so that the generated waveform matches the input waveform. The VAE is trained on $25,936$ dCRAB-derived waveforms with an 8:2 train-test split (see Sec. S3 of the Supplemental Material \cite{SM} for more details of the preparation of the training data).\par
Figure \ref{fig1}(b) shows examples of input waveforms from the test data (blue solid lines), which were not used during training, and corresponding output waveforms (orange dashed lines) for the trained model. The input and output waveforms agree well, indicating that the VAE has been successfully trained. Figure \ref{fig1}(c) shows waveforms generated from randomly sampled vectors in the latent space. Smooth waveforms distinct from the training data can be generated, demonstrating the generative capability of the learned latent space.\par
\begin{figure}[t]
\begin{center}
\includegraphics[width=84mm]{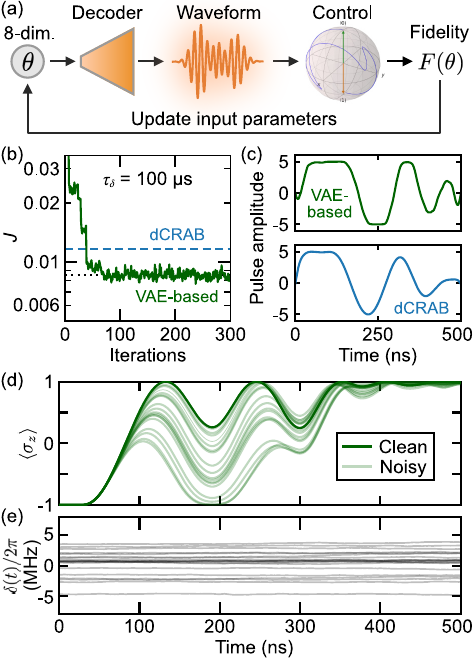}
\end{center}
\caption{(a) A schematic illustration of pulse waveform optimization using the trained VAE decoder.
$\boldsymbol{\theta}$ denotes the latent-space parameters used for optimization, and $F$ represents the fidelity of quantum control achieved by the decoded pulse waveform. (b) Log-scale plot of the average infidelity $J$ for $\tau_\delta = 100\,\mu\mathrm{s}$ as a function of the number of optimization iterations for the VAE-based method. The blue dashed line indicates the best infidelity achieved by dCRAB optimization, while the black dotted line serves as a guide to the converged infidelity of the VAE-based method. (c) Optimized pulse waveforms obtained using the VAE-based method (green solid line) and dCRAB optimization (blue solid line). (d) Time evolution of $\langle \sigma_z \rangle$ under a pulse optimized using the VAE-based method, where $\hat{\sigma}_z$ denotes the Pauli $z$ matrix. The solid green line shows the noiseless (clean) dynamics, while the light green solid lines show the results of noisy simulations for twenty independent realizations of the Ornstein--Uhlenbeck noise. (e) The corresponding trajectories of the detuning noise $\delta (t)$ for the same twenty realizations.
}
\label{fig2}
\end{figure}
We propose a VAE-based pulse optimization method using the trained VAE decoder above [Fig. \ref{fig2}(a)]. The parameters to be optimized are taken as the 8-dimensional latent variables $\boldsymbol{\theta}$. Starting from randomly chosen parameters, a waveform is generated through the trained decoder. The qubit is irradiated with the control pulse defined by the generated waveform, and the quantum state is time-evolved. The fidelity between the final state and the desired state is evaluated by calculating the quantum fidelity $F(\boldsymbol{\theta})=\left|\langle\psi_{\mathrm{target}}|\psi(T;\boldsymbol{\theta})\rangle\right|$. Optimization was performed using the Nelder--Mead algorithm \cite{Nelder1965, Gao2012} to minimize the cost function, which is defined as an average infidelity $J$:
\begin{equation}
J(\boldsymbol{\theta})=\frac{1}{N_\mathrm{ou}}\sum_{j=1}^{N_\mathrm{ou}}\left[1-F_j(\boldsymbol{\theta})\right],
\label{eq:cost_function_nm}
\end{equation}
where $j$ indexes each OU noise realization. By iteratively updating $\boldsymbol{\theta}$ to minimize $J(\boldsymbol{\theta})$, the optimal latent variables $\boldsymbol{\theta}^{*}$ are obtained. The numerical optimizations were performed using the Quantum Optimal Control Suite (QuOCS) \cite{Rossignolo2023}.\par
Figure \ref{fig2}(b) shows the iteration-number dependence of the average infidelity $J$. In our method (green solid line), the infidelity decreases step by step and reaches $J_{\mathrm{VAE}}=0.009$, which is $25\%$ smaller than the best infidelity obtained from the dCRAB-derived waveform $J_{\mathrm{dCRAB}}=0.012$ (blue dashed line), indicating that higher quantum fidelity is achieved compared with the existing method.\par
Figure \ref{fig2}(c) plots the amplitudes of the optimized waveforms after optimization by our method (top) and the dCRAB method (bottom). The waveform optimized by dCRAB has a smooth shape resembling a superposition of sinusoidal waves, a consequence of its basis-function representation. In contrast, the waveform optimized by our VAE-based method exhibits a non-monotonic shape intermediate between a square wave and a sinusoidal wave. This means that the VAE can generate waveforms that are difficult to express with dCRAB's basis-function representation, which likely explains the improved accuracy.\par
Figure \ref{fig2}(d) shows the time dependence of the expectation value of $\sigma_z$ for the VAE-based optimized waveform shown in the top panel of Fig. \ref{fig2}(c). The dark green solid line represents the time evolution without noise. Starting from an expectation value of $-1$, the state evolves under the pulse irradiation and reaches a value close to $1$. On the other hand, the light green solid lines show the time evolution with the OU noise, where the corresponding detuning noise $\delta (t)$ is depicted in Fig. \ref{fig2}(e) (see Sec. S2 of the Supplemental Material \cite{SM} for the noise parameters). The detuning is almost constant throughout the time evolution since $\tau_\delta$ of $100\,\mu\mathrm{s}$ is much longer than the duration of 500 ns. Although $\langle \sigma_z \rangle$ takes different values during the time evolution due to noise, it reaches a value close to $1$ at the final time under all noise conditions. Thus, high quantum fidelity is achieved because the system ultimately reaches the desired quantum state regardless of noise.\par
Significantly, in the conventional dCRAB optimization, the variables to be optimized are the Fourier-basis coefficients, whose number grows with the basis size and the number of superiterations. On the other hand, in our VAE-based method, the optimization variables are the low-dimensional latent variables $\boldsymbol{\theta}$. Because the number of variables is greatly reduced, a direct-search method such as Nelder--Mead explores a vastly lower-dimensional space, requiring fewer cost-function evaluations than conventional methods and therefore achieving a substantial speedup.\par
\begin{figure}[t]
\begin{center}
\includegraphics[width=84mm]{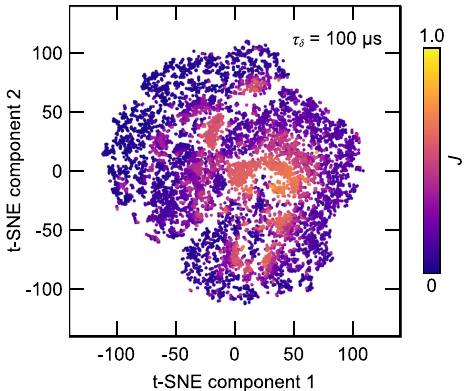}
\end{center}
\caption{Visualization of the data structure in the latent space.
The training dataset is encoded in an 8-dimensional latent space, and its structure is visualized by reducing the dimensionality from 8 to 2 using t-SNE while preserving neighborhood relationships. Each point represents a waveform in the dataset, and its color corresponds to the average infidelity $J$ at $\tau_\delta = 100\,\mu\mathrm{s}$.
}
\label{fig3}
\end{figure}
Figure \ref{fig3} shows a two-dimensional visualization of the VAE latent space, where each point represents a waveform in the training dataset mapped into the latent space by the trained encoder. The t-distributed stochastic neighbor embedding (t-SNE) method was used to project the high-dimensional latent points onto a two-dimensional plane while preserving their neighborhood relationships \cite{vandermaaten2008, vandermaaten2014}. The color of each point indicates the average infidelity $J$ obtained when the corresponding pulse waveform is applied at $\tau_\delta=100\,\mu\mathrm{s}$. Points with similar colors cluster together, showing that infidelity varies continuously across the latent space. This continuity makes optimization in the latent space feasible.\par
\begin{figure}[t]
\begin{center}
\includegraphics[width=84mm]{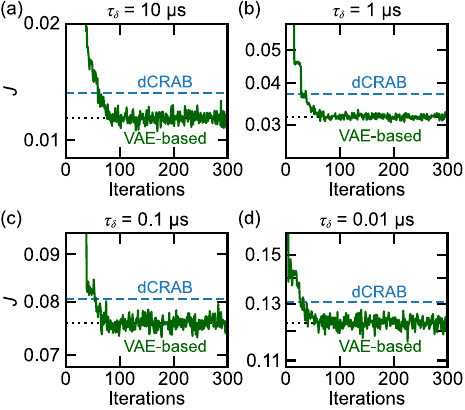}
\end{center}
\caption{Log-scale plots of the average infidelity $J$ as a function of the number of optimization iterations for the VAE-based method. The blue dashed line indicates the best infidelity achieved by dCRAB optimization, while the black dotted line serves as a guide to the converged infidelity of the VAE-based method. Panels (a)--(d) correspond to $\tau_\delta = 10,1,0.1,0.01\,\mu\mathrm{s}$, respectively.
}
\label{fig4}
\end{figure}
While the above discussion focused on the results at $\tau_\delta=100\,\mu\mathrm{s}$, our trained VAE model can also be applied to models with other physical parameters. Figure \ref{fig4} shows the iteration-number dependence of the average infidelity $J$ at $\tau_\delta=10, 1, 0.1,$ and $0.01\,\mu\mathrm{s}$ in (a), (b), (c), and (d), respectively (see Sec. S2 of the Supplemental Material \cite{SM} for the detailed noise parameters). In our method (green solid lines), the average infidelity decreases step by step. The best average infidelities were $J_{\mathrm{VAE}}=0.011, 0.032, 0.076, 0.123$ for our VAE-based method and $J_{\mathrm{dCRAB}}=0.013, 0.037, 0.080, 0.131$ for the conventional dCRAB method for $\tau_\delta=10, 1, 0.1, 0.01\,\mu\mathrm{s}$, respectively. For all values of $\tau_\delta$, the average infidelity becomes smaller than the best infidelity obtained from the dCRAB training data (blue dashed lines), indicating that higher quantum fidelity is achieved compared with the conventional dCRAB method. Importantly, the same trained VAE decoder was used for all cases of $\tau_\delta=100, 10, 1, 0.1, 0.01\,\mu\mathrm{s}$. Although features of the optimal waveforms change with the conditions, a single trained decoder can generate high-fidelity pulse waveforms under various conditions.\par
%
%
%
%
% Conclusions
%
In conclusion, we have demonstrated that a convolutional VAE compresses high-dimensional pulse waveforms into low-dimensional latent vectors, and that direct optimization in this latent space yields higher-fidelity pulses than waveforms optimized using the conventional dCRAB method. A single trained model can optimize waveforms across different noise-parameter regimes without retraining, even when the optimal waveform features change with the parameters. This generalization is possible because the learned latent space represents waveforms for different physical parameters and infidelity varies smoothly within the latent space. Our method is platform-agnostic, applicable not only to the spin qubits demonstrated in this work, but also to superconducting, ion-trap, and neutral-atom qubits, and its benefits grow with waveform dimensionality, making it particularly suitable for complex multi-qubit control. By improving operation fidelity, our approach reduces computational errors and opens a path toward quantum error correction and scalable generative-model-based quantum control.\par
\vspace{0.5\baselineskip}
\textit{Acknowledgments.} The authors thank Hendry M. Lim (National University of Singapore) for his advice and discussions. This work was supported by JST BOOST Program Japan (No. JPMJBY25C8) and Adopting Sustainable Partnerships for Innovative Research Ecosystem (ASPIRE) program (No. JPMJAP24C1). This work was partially supported by JSPS KAKENHI, Japan, through Grant-in-Aid for Transformative Research Areas (No. JP22H05114) and Grant-in-Aid for Early-Career Scientists (No. JP24K16985). Y.M. was supported by the Center of Innovations for Sustainable Quantum AI from JST (No. JPMJPF2221).\par
\end{document}